\documentclass[12pt,a4paper]{article}
\usepackage[margin=20.4mm]{geometry}
\usepackage{amsmath,amssymb,amsthm,mathtools,bm,graphicx,booktabs,microtype,xcolor,hyperref}
\hypersetup{colorlinks=true,linkcolor=blue,citecolor=blue,urlcolor=blue,
pdftitle={Hermitian Spectral Reduction in Multiband Quantum Systems: Fiberwise Observables and Orbital-Current Geometry},
pdfauthor={Zhongze Guo, Bei Xu, Qiang Gu}}
\numberwithin{equation}{section}
\newcommand{\kk}{\mathbf k}
\newcommand{\pp}{\mathbf p}
\newcommand{\one}{\mathbf{1}}

\newcommand{\dd}{\mathrm d}
\newcommand{\calH}{\mathcal H}
\newcommand{\Ran}{\operatorname{Ran}}
\newcommand{\calU}{\mathcal U}
\newcommand{\eps}{\varepsilon}

\newtheorem{theorem}{Theorem}[section]
\newtheorem{proposition}[theorem]{Proposition}
\newtheorem{corollary}[theorem]{Corollary}

\title{\Large Hermitian Spectral Reduction in Multiband Quantum Systems:\\[2pt]
\Large Fiberwise Observables and Orbital-Current Geometry}
\author{Zhongze Guo$^{1}$, Bei Xu$^{2}$, and Qiang Gu$^{1,\ast}$\\[5pt]
\normalsize $^{1}$Department of Physics and Institute of Theoretical Physics,\\
\normalsize University of Science and Technology Beijing, Beijing 100083, China\\[3pt]
\normalsize $^{2}$Institute for Advanced Study, Tsinghua University, Beijing 100084, China\\[4pt]
\normalsize $^{\ast}$Corresponding author: \texttt{qgu@ustb.edu.cn}}
\date{}
\begin{document}
\maketitle
\begin{abstract}
Band projection does not generally ensure that a differential observable preserves fixed-energy fibers. We develop a local operator framework that characterizes this compatibility for Hermitian first-order observables in multicomponent quantum systems. For a smooth isolated eigenspace with scalar dispersion, coarea coordinates separate energy-tangent and transverse generators, while the associated half-density preserves formal symmetry. The complete band-compressed differential expression acts locally within energy fibers if and only if it commutes with every smooth energy filter, equivalently if its projected principal symbol annihilates the energy differential. When this criterion holds, we distinguish the physical fiber expression from a tangential-first prescription. Their difference is a Hermitian intraband term built from inter-subspace derivatives, with internal-state expectations bounded jointly by the quantum metric and the observable vertex. We derive its transformation under arbitrary changes of transverse lift and give a necessary and sufficient condition for lift independence. For antisymmetric first moments of common-charge velocity currents, spectral compatibility follows from the Hellmann--Feynman identity without assuming a common complementary gap. We express the comparison vector through conventional orbital-moment matrices and the chosen lift, and derive the complete physical fiber operator, including covariant tangential transport and the intrinsic moment. Analytic controls, a finite-range Wannier model, and rank-two five-band tests illustrate the general framework in distinct multicomponent settings. The resulting operator-level consistency criterion clarifies when a physical differential observable admits a fixed-energy fiber expression and when geometric comparisons depend on the chosen reduction prescription.
\end{abstract}

\section{Introduction}\label{sec:intro}
Band projection selects an internal eigenspace but does not, by itself, ensure that a differential observable acts separately at each value of the band energy. Momentum-dependent eigenspaces carry Berry connections, quantum metrics, and interband geometric tensors \cite{Berry1984,WilczekZee,ProvostVallee,SundaramNiu,XiaoRMP}. How these structures enter an observable depends also on its microscopic operator vertex. Position-weighted quantities make the issue particularly clear: in a momentum-independent microscopic basis, position acts by momentum differentiation, which differentiates both the band states and their envelopes \cite{CulcerYaoNiu}.

The momentum-space representation of position in crystals and multiband envelope dynamics were developed in early band theory, notably in the Luttinger--Kohn and Blount formulations \cite{LuttingerKohn1955,Blount1962}. Complementary advances established the topological and geometric significance of band eigenstates, from quantized Hall conductance and holonomy to the Berry--Zak description of crystalline phases \cite{TKNN1982,Simon1983,Zak1989}. Quantum-state distance was further connected to the geometry of quantum evolution \cite{AnandanAharonov1990}. These developments provide the foundations for band geometry, but the geometry of an eigenspace alone does not decide whether a particular band-compressed differential observable preserves each fixed-energy fiber.

Restricting to a fixed band energy introduces a structure distinct from internal band projection. In a regular momentum-space chart, coarea coordinates replace one momentum variable by the band energy $E=\varepsilon(\pp)$, giving the space of states in the selected eigenspace a local direct-integral representation over $E$. The accompanying half-density preserves the inner product and the formal symmetry of first-order differential expressions. The transformed observable contains generators tangent to an energy surface and a generator that differentiates between neighboring surfaces. We determine when the complete band-compressed observable acts within individual energy fibers, compare its physical fiber expression with a \emph{tangential-first} construction that removes the transverse generator before compression, and characterize how this comparison depends on the transverse lift used to identify neighboring energy surfaces.

Fixed-energy descriptions pervade band physics, from Fermi-surface integrals to monochromatic and energy-filtered states. For position-weighted observables, however, restricting the allowed states does not automatically restrict the operator: momentum derivatives may connect neighboring energy surfaces. Even when the complete physical operator acts within one energy fiber, removing the transverse generator before band projection can produce a lift-dependent comparison. A systematic theory must therefore determine both when spectral restriction is compatible with an observable and which geometric terms belong to the original operator.

In an earlier Dirac electron-vortex study, a Hermitian comparison identity and a quantum-metric--vertex bound were applied to a packet--beam magnetic-moment contrast \cite{GuoXuGuDirac}. The present article addresses the general setting of smooth isolated eigenspaces with scalar dispersion and establishes four structural results: a necessary and sufficient criterion for energy-fiber compatibility, an exact transformation law under changes of transverse lift, a corresponding lift-independence condition, and complete fiber expressions for orbital-current moments. The construction requires neither the Dirac algebra nor equal complementary gaps. Together, these results provide an operator-level foundation for fixed-energy observables and identify the geometric information selected by the observable and the reduction procedure.

Rigorous theories of effective Bloch dynamics have established the controlled reduction to isolated-band subspaces under slowly varying perturbations \cite{Nenciu1991,PanatiSpohnTeufel2003}. This form of band reduction is distinct from asking whether a projected differential observable is decomposable over a chosen band energy. Quantum geometry also governs responses ranging from flat-band superfluidity to nonadiabatic dynamics \cite{PeottaTorma2015,Kolodrubetz2017}, and recent reviews highlight its expanding significance in quantum materials \cite{LiuQiangLuXie2025,YuReview2025,VermaMollHolderQueiroz2026}. These developments make it important to separate geometric properties of eigenstates from the observable- and spectral-prescription-dependent manner in which they enter particular physical quantities.

For a Hermitian first-order observable, the energy-filter commutator is determined by the contraction of its projected principal symbol with the energy differential. Its vanishing is the necessary and sufficient condition for local energy-fiber compatibility on a common smooth core \cite{Kato,ReedSimonIV}. The resulting physical fiber operator is then well defined as a differential expression, although its comparison with a tangential-first construction can still depend on the transverse lift. We determine this dependence and distinguish it from ordinary $U(r)$ frame covariance.

Gauge-invariant projector calculus and operator-based projected dynamics provide systematic descriptions of multiband geometry \cite{MitscherlingAvdoshkinMoore,XuHallerHegde}; generalized quantum-state and optical-response geometries supply related, but distinct, observable constructions \cite{AvdoshkinPopov2023,AhnGuoNagaosa2022}. For orbital-current moments, the relevant physical background is the modern theory of orbital magnetization, including its local and itinerant contributions \cite{Thonhauser2005,Ceresoli2006,ShiVignaleXiaoNiu2007} and spectroscopic current sum rules \cite{SouzaVanderbilt2008}. In the present setting, the Hellmann--Feynman identity makes the compressed principal vector field of an antisymmetric common-charge velocity-current moment tangent to the energy surface. We express the difference between the two operator prescriptions through conventional gap-weighted orbital-moment matrices \cite{XiaoRMP,ChangNiu2008,ZhongMooreSouza}, while deriving the complete physical fiber operator, which already contains the intrinsic orbital moment.

Several controls distinguish these statements. A scalar position operator illustrates the failure of energy-fiber compatibility; a coordinate shear demonstrates the dependence of a tangential-first comparison on the transverse lift; and a one-dimensional orbital-coherence model exhibits a nonzero comparison even without a curvature two-form. Building on the Wannier description of crystalline states \cite{Wannier1937} and modern localized-orbital methods \cite{MarzariVanderbilt1997,MarzariReview2012}, a finite-range three-dimensional model supplies an explicit microscopic current vertex, while a rank-two five-band example checks the matrix-valued relations with unequal complementary gaps. Field-induced positional shifts and Bloch-electron dynamics provide a complementary response-theory context \cite{GaoYangNiu}. We finally connect the operator framework to energy-resolved preparations and the interpretation of measured current moments.

\section{Coarea representation of fixed-energy states}\label{sec:coarea}
Let $H(\pp)$ be a smooth $N\times N$ Hermitian matrix defined on an open momentum-space domain $\mathcal D\subseteq\mathbb R^d$, or locally on the Brillouin torus. We work in a momentum-independent orthonormal microscopic basis with measure $\dd^d p$. If the microscopic basis depends on momentum, the position operator must also include the corresponding basis connection. Assume that $H$ has a smooth, isolated spectral projector $P$ of constant rank $r$ satisfying
\begin{equation}\label{eq:proj}
 P(\pp)^2=P(\pp)=P(\pp)^\dagger,\qquad H(\pp)P(\pp)=\eps(\pp)P(\pp),\qquad Q=\one-P.
\end{equation}
Thus $H$ has a single scalar dispersion $\eps$ on $\Ran P$. The selected subspace may describe a nondegenerate band or an exactly degenerate multiplet, but not a collection of bands with distinct dispersions. Consider a regular local chart of the energy surface $\Sigma_E=\{\pp:\eps(\pp)=E\}$, with coordinates $\pp=(x_1,\ldots,x_{d-1},p_n)$ chosen so that
\begin{equation}\label{eq:regular}
 v_n(\pp)=\partial_{p_n}\eps(\pp)\ne0,\qquad v_i=\partial_{p_i}\eps.
\end{equation}
By the implicit-function theorem, $p_n=p_n(x,E)$ on this chart. The derivatives at fixed energy are
\begin{equation}\label{eq:tangent}
 D_a=\left.\partial_{x_a}\right|_E
 =\partial_{p_a}-\frac{v_a}{v_n}\partial_{p_n},\quad
 \partial_{p_a}=D_a+v_a\partial_E,\quad
 \partial_E=\frac1{v_n}\partial_{p_n}.
\end{equation}
These identities are purely kinematic and require no internal spinor structure. The $D_a$ are tangent to $\Sigma_E$, whereas $\partial_E$ changes energy at fixed $x$. Throughout, ``normal'' denotes this chart-dependent transverse direction; it need not coincide with the Euclidean normal to the energy surface.

The corresponding local coarea measure is
\begin{equation}\label{eq:coarea}
 \dd^d p=\frac{\dd E\,\dd^{d-1}x}{|v_n|}.
\end{equation}
It induces a local direct-integral representation of the ambient $N$-component Hilbert space,
\begin{equation}\label{eq:direct}
 L^2(\mathcal D,\dd^dp;\mathbb C^N)
 \simeq\int^{\oplus}\dd E\,\calH_E,\qquad
 \calH_E=L^2(\dd^{d-1}x;\mathbb C^N),
\end{equation}
through the unitary half-density transformation
\begin{equation}\label{eq:half}
 (\calU_c\Psi)(E,x)=|v_n(x,E)|^{-1/2}\Psi(x,p_n(x,E)).
\end{equation}
For Eq.~\eqref{eq:direct}, $\mathcal D$ is understood to be the portion of the domain covered by the chosen chart, and the integration domain in $x$ is its section at energy $E$. For the full $N$-component space, this is a change of variables defined using the selected dispersion, not a spectral decomposition of the entire matrix Hamiltonian $H$. Upon restriction to band sections satisfying $P\Psi=\Psi$, however, $H$ acts as multiplication by $E$, and the restricted direct integral gives a local spectral representation of $H$ on the selected subspace. The corresponding fibers consist of sections valued in $\Ran P(E,x)$, with the chart-dependent integration domains understood throughout.

For $d=1$, a regular local energy fiber has no continuous transverse momentum coordinate. An ideal monochromatic state is specified by data in a single fiber, or approximated by normalized narrow-energy wave packets; it is not a nonzero ambient $L^2$ state supported on the measure-zero set $\Sigma_{E_0}$. This distinction is important when interpreting derivatives between energy fibers and their expectation values. General direct-integral theory provides the operator-theoretic setting \cite{ReedSimonIV}.

\section{Hermitian first-order observables}\label{sec:abstract}
Unless stated otherwise, the following differential identities are understood on smooth, compactly supported sections of the isolated subbundle in a regular chart. We assume the coefficients are sufficiently differentiable for all operations below. Here ``Hermitian'' means that the matrix coefficients are Hermitian and the differential expression is formally symmetric on this common core; self-adjointness of a particular realization requires additional domain information. Consider a matrix-valued first-order observable of the form
\begin{equation}\label{eq:O}
 \hat O=W+i\hbar\sum_{i=1}^{d}\left(B_i\partial_{p_i}+\frac12\partial_{p_i}B_i\right),\qquad
 W=W^\dagger,\quad B_i=B_i^\dagger.
\end{equation}
In the symmetric-ordering term, $\partial_{p_i}B_i$ differentiates the matrix coefficient alone; it does not denote the composite operator $\partial_{p_i}\circ B_i$. Applying the unitary coarea transformation in Eq.~\eqref{eq:half} gives
\begin{subequations}\label{eq:split}
\begin{align}
 \widetilde O:=\calU_c\hat O\calU_c^{-1}&=O_{\rm tan}+O_{\rm nor},\\
 O_{\rm tan}&=W+i\hbar\sum_a\left(B_aD_a+\frac12D_a B_a\right),\\
 O_{\rm nor}&=i\hbar\left(B_E\partial_E+\frac12\partial_E B_E\right),\qquad
 B_E=\sum_{i=1}^{d} v_i B_i.
\end{align}
\end{subequations}
The energy-normal coefficient $B_E$ is the contraction of the principal symbol with the band-energy gradient; we also write $\mathsf B_\eps:=B_E$. An original $\partial_{p_n}$ term contributes to $B_E$ through $B_n$, but not to $O_{\rm tan}$ in this chart. All coefficients in Eq.~\eqref{eq:split} are expressed in $(E,x)$ coordinates, and $D_a$ differentiates them at fixed $E$. The half-density factor $|v_n|^{-1/2}$ in Eq.~\eqref{eq:half} is needed to retain the symmetric ordering with respect to the flat direct-integral measure.

To verify the transformed ordering, set $J(x,E)=|v_n(x,E)|^{-1}$, so that $\dd^dp=J\,\dd E\,\dd^{d-1}x$. The matrix-valued first-order differential part $X=\sum_{i=1}^dB_i\partial_{p_i}$ takes the form
\begin{equation}\label{eq:coarea_pushforward}
 X=\sum_{a=1}^{d-1}B_aD_a+\mathsf B_\eps\partial_E,
 \qquad \mathsf B_\eps=\sum_{i=1}^d v_iB_i.
\end{equation}
This identity includes a possible derivative along the eliminated coordinate $p_n$. The coefficient derivatives obey the Jacobian identity
\begin{equation}\label{eq:coarea_divergence}
 \sum_a D_aB_a+\partial_E\mathsf B_\eps
 =\sum_i\partial_{p_i}B_i+\sum_iB_i\partial_{p_i}\ln|v_n|.
\end{equation}
Conjugation by $J^{1/2}=|v_n|^{-1/2}$ then combines the Jacobian-dependent terms into the symmetric ordering in Eq.~\eqref{eq:split}. This is a local identity, with the coefficients understood as their pullbacks to $(E,x)$.

The distinction between two orders of construction is now essential. The physical-operator-first expression $P\widetilde OP$ compresses the complete microscopic observable after the coarea transformation. The tangential-first expression $P O_{\rm tan}P$ instead removes the energy-normal generator before compression. Both are local differential expressions, but the latter need not equal the fiber expression of the former. A corresponding Hermitian comparison identity has been used in the Dirac setting \cite{GuoXuGuDirac}; non-Abelian wave-packet transport provides related background on matrix-valued band geometry \cite{ShindouImura2005}. Here we state and prove the identity for the general coefficients in Eq.~\eqref{eq:O}, before turning to the energy-fiber criterion and dependence on the transverse lift.

\begin{theorem}[Hermitian comparison identity]\label{th:comparison}
Let $P$ and $B_E$ be sufficiently smooth on a regular product neighborhood of a fixed-energy shell, and assume that
\begin{equation}\label{eq:intrazero}
 PB_EP=0
\end{equation}
holds throughout this neighborhood. On smooth sections of $\Ran P$, the compressed energy-normal expression has no $\partial_E$ term and acts by Hermitian matrix multiplication:
\begin{equation}\label{eq:C}
 P O_{\rm nor}P=\frac{i\hbar}{2}(C_E-C_E^\dagger),\qquad
 C_E=PB_EQ(\partial_EP)P.
\end{equation}
Consequently,
\begin{equation}\label{eq:delta}
 \delta O:=P O_{\rm tan}P-P\widetilde OP=-\frac{i\hbar}{2}(C_E-C_E^\dagger).
\end{equation}
The identity is covariant under smooth changes of orthonormal frame in $\Ran P$. The division into tangential and energy-normal terms refers to a chosen spectral chart; covariance under intraband frame changes does not imply independence of the transverse lift.
\end{theorem}
\begin{proof}
For a smooth band section $\psi=P\psi$, the product rule and $P(\partial_EP)P=0$ give
\begin{equation}
 PB_E\partial_E(P\psi)=PB_EQ(\partial_EP)P\psi=C_E\psi.
\end{equation}
The term containing $P\partial_E\psi$ vanishes because $PB_EP=0$. Differentiating this identity with respect to $E$ throughout the regular neighborhood and sandwiching it between projectors gives
\begin{equation}\label{eq:diffzero}
 P(\partial_EB_E)P=-C_E-C_E^\dagger.
\end{equation}
Substitution into the symmetrically ordered normal generator yields $i\hbar[C_E-(C_E+C_E^\dagger)/2]$, proving Eqs.~\eqref{eq:C}--\eqref{eq:delta}.
\end{proof}

Using $\partial_E=v_n^{-1}\partial_{p_n}$ from Eq.~\eqref{eq:tangent} and defining $B_N=B_E/v_n$, we obtain the equivalent expression
\begin{equation}\label{eq:CN}
 C_E=PB_NQ(\partial_{p_n}P)P,\qquad B_N=\frac{1}{v_n}\sum_{i=1}^{d}v_iB_i.
\end{equation}
Thus the comparison depends on the band projector, the microscopic observable vertex, and the chosen transverse lift, but not on an unspecified energy derivative of the intraband envelope. Additional cancellations can occur for particular families of states even without the neighborhood condition. The next section gives the criterion for the complete compressed differential expression.

\section{Energy-fiber compatibility of projected observables}\label{sec:decomp}
Before comparing reduction prescriptions, one must establish whether the original band-projected observable acts within individual energy fibers. The following proposition gives the exact criterion for the complete compressed first-order differential expression.

\begin{proposition}[Fiberwise decomposability]\label{prop:decomp}
On smooth, compactly supported band sections in a regular spectral patch, the commutator with multiplication by the band energy $E$ is
\begin{equation}\label{eq:comm}
 [P\widetilde OP,E]=i\hbar PB_EP.
\end{equation}
For the first-order expression in Eq.~\eqref{eq:O}, the complete compression $P\widetilde OP$ contains no $\partial_E$ term if and only if $PB_EP=0$ on the chart. Under this condition, the complete compression itself induces the local fiber differential expression, with no surviving energy-normal derivative. The criterion alone does not construct a globally decomposable self-adjoint operator.
\end{proposition}
\begin{proof}
Since $D_aE=0$, tangential derivatives commute with multiplication by $E$, as do all zeroth-order terms. Only the energy-normal generator contributes: $[B_E\partial_E,E]=B_E$. Compression by $P(E,x)$ gives Eq.~\eqref{eq:comm}. On band sections, the coefficient of $\partial_E$ is $PB_EP$; its vanishing is therefore both necessary and sufficient for the absence of energy-normal derivatives.
\end{proof}

\begin{corollary}[Commutation with smooth energy filters]\label{cor:filter}
For every smooth function $f$ of the band energy on the spectral interval,
\begin{equation}\label{eq:filter}
 [P\hat O P,f(\eps)]=i\hbar f'(\eps)\,P\mathsf B_\eps P,\qquad
 \mathsf B_\eps:=\sum_{i=1}^d B_i\partial_{p_i}\eps.
\end{equation}
Thus, on the common smooth band core, the compressed first-order expression commutes with every smooth energy filter if and only if $P\mathsf B_\eps P=0$. The condition is independent of which momentum coordinate is eliminated in a regular energy-shell chart.
\end{corollary}
\begin{proof}
Since $f(\eps)$ acts by scalar multiplication, the product rule gives $[\hat O,f(\eps)]=i\hbar f'(\eps)\mathsf B_\eps$. No derivative acts on the band section. Because $P$ commutes pointwise with $f(\eps)$, compression yields Eq.~\eqref{eq:filter}. Taking $f(E)=E$ proves necessity of the condition; sufficiency follows directly from the same identity.
\end{proof}

Equation~\eqref{eq:filter} is the first-order principal-symbol commutator identity in the band/coarea setting: $\mathsf B_\eps$ is the contraction of the principal symbol of $\hat O$ with the energy differential $\dd\eps$. The vanishing of its compression is invariant under a smooth reparametrization $E'=F(E)$ with $F'(E)\ne0$, since $P\mathsf B_{E'}P=F'(E)P\mathsf B_E P$. The equivalence is understood on the common local differential-operator domain specified above.

No Berry connection appears explicitly in the filter commutator: the band energy acts as a scalar on the selected eigenspace, so only the projected principal symbol enters. By contrast, splitting the differential expression into tangential and transverse generators requires a choice of transverse lift.

Proposition~\ref{prop:decomp} and Theorem~\ref{th:comparison} now supply two complementary results: an intrinsic test of energy-fiber compatibility for the complete physical compression and an exact comparison with a tangential-first construction. The latter can differ even when the physical operator is already fiberwise. The global operator-domain questions remain distinct from these local identities \cite{Kato,ReedSimonIV}.

\subsection{Local form of the physical fiber operator}\label{sec:bandfiber}
Let $U(E,x)$ be a smooth local orthonormal frame, with $U^\dagger U=\one_r$ and $UU^\dagger=P$. A band section in the coarea representation can be written as $\Psi(E,x)=U(E,x)\eta(E,x)$. If $P\mathsf B_\eps P=0$ throughout a regular chart, the complete compressed observable of Eq.~\eqref{eq:O} takes the form
\begin{align}
 U^\dagger\widetilde O U\eta={}&U^\dagger WU\eta
 +i\hbar\sum_a\left[U^\dagger B_aU\,D_a\eta+U^\dagger B_a(D_aU)\eta+\frac12U^\dagger(D_aB_a)U\eta\right]\nonumber\\
 &+\frac{i\hbar}{2}(\Gamma_E-\Gamma_E^\dagger)\eta,\qquad\label{eq:physical_fiber_general}
 \Gamma_E=U^\dagger\mathsf B_\eps Q(\partial_E U).
\end{align}
The derivatives $D_a\eta$ act along the energy surface, and all remaining terms are local matrix multiplications. In particular, the final term originates from compressing the energy-normal generator: it is absent from the tangential-first prescription but already belongs to the original physical observable. Equation~\eqref{eq:physical_fiber_general} is a local frame representation. Under a change $U\mapsto UG$ and $\eta\mapsto G^\dagger\eta$, its terms combine covariantly, including the inhomogeneous derivatives of $G$. No global frame is assumed.

\section{Observable-dependent geometric selection}\label{sec:selection}
The Hermitian comparison identity holds for general matrix-valued first-order observables, but the value of the comparison depends on the particular observable, the geometry of the selected eigenspace, and the chosen transverse lift. Choose a smooth local orthonormal frame $U(\pp)$ for the isolated rank-$r$ subspace. The relevant inter-subspace product is
\begin{equation}\label{eq:general_vertex}
 \Gamma_E=U^\dagger B_EQ(\partial_E U)
\end{equation}
It transforms by conjugation under a smooth frame change $U\mapsto UG$: the component $Q(\partial_E U)$ transforms as $Q(\partial_E U)G$, even when $G$ depends on momentum. By Theorem~\ref{th:comparison}, the Hermitian comparison is
\begin{equation}\label{eq:general_delta}
 \delta\mathfrak O=-\frac{i\hbar}{2}(\Gamma_E-\Gamma_E^\dagger).
\end{equation}
Thus the comparison selects the anti-Hermitian part of an observable-weighted inter-subspace derivative. It is not determined by the quantum metric or Berry curvature alone: it also depends on the energy-normal principal coefficient $B_E$. Observable-dependent quantum-geometric bounds have been studied in other response settings \cite{ShinadaNagaosa2025}; the following bound applies specifically to the comparison defined in Eq.~\eqref{eq:general_delta}.

To make the observable dependence explicit, take a normalized internal vector $\chi$ in the local $r$-dimensional frame and set $|a_\chi\rangle=QB_EU\chi$ and $|b_\chi\rangle=Q(\partial_EU)\chi$. Here $QB_EU$ is the inter-subspace part of the observable's energy-normal principal coefficient, which we call its \emph{observable vertex}. The Cauchy--Schwarz inequality yields the state-resolved bound
\begin{equation}\label{eq:bound_general}
 |\chi^\dagger\delta\mathfrak O\chi|^2
 \leq \hbar^2(\chi^\dagger\mathcal V_E\chi)(\chi^\dagger g_{EE}\chi),\quad
 \mathcal V_E=U^\dagger B_EQB_EU,\quad
 g_{EE}=(Q\partial_EU)^\dagger(Q\partial_EU).
\end{equation}
Indeed, $\chi^\dagger\delta\mathfrak O\chi=\hbar\,\operatorname{Im}\langle a_\chi|b_\chi\rangle$, and the absolute value is at most $\hbar\|a_\chi\|\|b_\chi\|$. The state-resolved bound shows how the observable vertex and the quantum metric jointly constrain the comparison: a nonzero expectation requires a nonvanishing imaginary overlap of their inter-subspace vectors. For a single-component system $P=\one$ and $Q=0$, so $\delta\mathfrak O=0$ even though a scalar differential observable need not preserve energy fibers, as shown in Sec.~\ref{sec:controls}.

The theory thus has two successive levels. The condition $PB_EP=0$ selects the observables whose complete compression is energy-fiber compatible; the inter-subspace overlap in Eq.~\eqref{eq:general_delta} then quantifies the difference from a tangential-first prescription. The relation of these operator constructions to measured packet--shell contrasts is developed in Sec.~\ref{sec:physical}.

\subsection{Transformation under a change of transverse lift}\label{sec:lift}
Let $\mathcal N$ be a smooth real vector field satisfying
$\mathcal N\eps=1$ throughout a regular neighborhood. Such a \emph{transverse lift} specifies how points on neighboring energy surfaces are identified. We define the associated energy-normal generator using symmetric ordering with respect to the ambient volume measure. When transferred to coarea coordinates, it is conjugated by the same half-density as the complete operator. The ordering includes the divergence of the lift, which must not be omitted.
With $B_\eps=\mathsf B_\eps=\sum_i v_iB_i$, its symmetric normal expression is
\begin{equation}\label{eq:liftgenerator}
 \hat O_{{\rm nor},\mathcal N}
 =i\hbar\left[B_\eps\mathcal N+
 \frac12\operatorname{div}_{\dd^dp}(B_\eps\mathcal N)\right].
\end{equation}
We define the complementary tangential expression by $\hat O_{{\rm tan},\mathcal N}=\hat O-\hat O_{{\rm nor},\mathcal N}$. Under $PB_\eps P=0$ in the neighborhood, the difference between its band compression and the complete physical compression has the frame representation
\begin{equation}
 \Gamma_{\mathcal N}=U^\dagger B_\eps Q(\mathcal N U),\qquad
 \delta\mathfrak O_{\mathcal N}
 =-\frac{i\hbar}{2}(\Gamma_{\mathcal N}-\Gamma_{\mathcal N}^\dagger).
\end{equation}

\begin{proposition}[Transverse-lift transformation]\label{prop:liftchange}
Assume $PB_\eps P=0$ throughout a regular neighborhood. For another real
lift $\mathcal N'=\mathcal N+T$, where $T\eps=0$, the comparison matrices,
identified at the same point of the shell and in the same band frame, obey
\begin{equation}\label{eq:liftchange}
 \delta\mathfrak O_{\mathcal N'}-
 \delta\mathfrak O_{\mathcal N}
 =-\frac{i\hbar}{2}(\Gamma_T-\Gamma_T^\dagger),\qquad
 \Gamma_T=U^\dagger B_\eps Q(TU).
\end{equation}
Thus the comparison is independent of all local choices of transverse lift if and only if $U^\dagger B_\eps Q(D_aU)$ is Hermitian for each tangent coordinate derivative $D_a$. This condition is stronger than covariance under changes of frame within $\Ran P$.
\end{proposition}
\begin{proof}
The proof uses the divergence defined by the fixed ambient measure $\dd^dp$. For any real lift $\mathcal N$, the product rule for the matrix-valued normal symbol reads
\begin{equation}\label{eq:liftdiv}
 \operatorname{div}_{\dd^dp}(B_\eps\mathcal N)
 =\mathcal N B_\eps+B_\eps\operatorname{div}_{\dd^dp}\mathcal N.
\end{equation}
For a smooth band section $\psi=P\psi$, the derivative part of the normal generator becomes
\begin{equation}\label{eq:liftproject1}
 PB_\eps\mathcal N(P\psi)
 =PB_\eps Q(\mathcal N P)P\psi=:C_{\mathcal N}\psi,
\end{equation}
where the derivative of the intraband envelope drops out by $PB_\eps P=0$. Because this condition holds throughout the neighborhood, its derivative along $\mathcal N$ gives
\begin{equation}\label{eq:liftproject2}
 P(\mathcal N B_\eps)P=-C_{\mathcal N}-C_{\mathcal N}^\dagger,
 \qquad P B_\eps P\,\operatorname{div}\mathcal N=0.
\end{equation}
Combining Eqs.~\eqref{eq:liftdiv}--\eqref{eq:liftproject2}, the divergence and symmetric-ordering terms give the Hermitian multiplication operator
\begin{equation}\label{eq:liftproject3}
 P\hat O_{{\rm nor},\mathcal N}P
 =\frac{i\hbar}{2}(C_{\mathcal N}-C_{\mathcal N}^\dagger),\qquad
 C_{\mathcal N}=PB_\eps Q(\mathcal N P)P.
\end{equation}
The half-density conjugation adds only scalar multiplication terms proportional to $PB_\eps P$, which vanish as well. The result is linear in the chosen lift under the neighborhood assumption, yielding Eq.~\eqref{eq:liftchange} when $\mathcal N'=\mathcal N+T$. On a regular patch, any real tangent vector field has the form $T=\sum_a\tau^aD_a$, with arbitrary smooth real functions $\tau^a$. The comparison is therefore unchanged for every such $T$ precisely when each $U^\dagger B_\eps Q(D_aU)$ has vanishing anti-Hermitian part.
\end{proof}

In the coordinate-shear example of Sec.~\ref{sec:controls}, $T=-\alpha\partial_x$, so $\Gamma_T=i\alpha/2$ in the rank-one frame. Equation~\eqref{eq:liftchange} then gives $\delta\mathfrak O_{\mathcal N'}-\delta\mathfrak O_{\mathcal N}=\hbar\alpha/2$, as obtained directly below.

\subsection{Controls for energy mixing and lift dependence}\label{sec:controls}
We first contrast the failure of energy-fiber compatibility with the lift dependence of a comparison that is otherwise well defined.

For the first control, take $d=N=1$, $H(p)=p$ on a regular momentum interval, and $\hat O=i\hbar\partial_p$. Then $P=1$, $E=p$, and $B_E=1$. Since $[\hat O,E]=i\hbar$, this position operator does not act within individual energy fibers. To see the physical consequence, choose a normalized real envelope $h\in C_c^\infty(\mathbb R)$, put $h_\sigma(t)=\sigma^{-1/2}h(t/\sigma)$, and consider
\begin{equation}\label{eq:nondpacket}
 \psi_{\sigma,\kappa}(E)=h_\sigma(E-E_0)e^{i\kappa E},\qquad
 \langle\psi_{\sigma,\kappa},\hat O\psi_{\sigma,\kappa}\rangle=-\hbar\kappa.
\end{equation}
For fixed $\sigma$, these packets have the same energy probability density, independently of $\kappa$, yet the position expectation can take arbitrarily different values (and can diverge as $\sigma\to0$ if $\kappa\propto\sigma^{-1}$). Energy-shell probabilities alone therefore do not fix the contribution of an observable containing an energy-normal derivative.

The second control shows that local fiberwise compatibility does not make the tangential-first comparison lift independent. Take local momentum coordinates $(x,y)$, set $E=y$, and define
\begin{equation}\label{eq:shearmodel}
 \begin{aligned}
 u(x)&=\binom{\cos(x/2)}{\sin(x/2)},\qquad P(x)=u(x)u(x)^\dagger,\\
 H(x,y)&=yP(x)+(y+\Delta)[\one-P(x)],\qquad\Delta>0.
 \end{aligned}
\end{equation}
Take $\hat O=i\hbar\sigma_y\partial_y$. The target band is smooth and isolated, with scalar dispersion $\eps=y$ and $P\sigma_yP=0$. Because $\partial_yP=0$, both the complete projected observable and the tangential-first construction vanish in the chart $(x,E=y)$:
\begin{equation}\label{eq:shearold}
 P\hat OP=0,\qquad P\hat O_{\rm tan}^{(x)}P=0,\qquad \delta O^{(x)}=0.
\end{equation}
Now use the sheared coordinates $\xi=x+\alpha E$ and $E=y$, for a fixed real parameter $\alpha$. This is a coordinate change, not a change of Hamiltonian or microscopic observable. Holding the original $x$ fixed gives $\partial_y=\partial_E|_\xi+\alpha\partial_\xi|_E$, and hence
\begin{equation}\label{eq:shearnew}
 \hat O=i\hbar\sigma_y(\partial_E+\alpha\partial_\xi),\qquad
 P(\xi,E)=P(\xi-\alpha E).
\end{equation}
The complete physical compression remains $P\hat OP=0$. However, discarding the new energy-normal generator before compression produces
\begin{equation}\label{eq:sheardelta}
 P\hat O_{\rm tan}^{(\xi)}P=\frac{\hbar\alpha}{2}P,\qquad
 \delta O^{(\xi)}=\frac{\hbar\alpha}{2}P.
\end{equation}
Indeed, $u^\dagger\sigma_y\partial_\xi u=-i/2$, and $C_E=+i\alpha P/2$ reproduces Eq.~\eqref{eq:sheardelta}. The shear therefore exposes a genuine distinction between internal $U(r)$ frame covariance and transverse-lift invariance. The physical compression remains unchanged, while the tangential-first comparison shifts by an exactly calculable amount.

\subsection{A non-current example without Berry curvature}\label{sec:oneD}
The mechanism is not specific to current moments or to a nonzero Berry-curvature two-form. In one momentum dimension, every curvature two-form vanishes identically, whereas the quantum metric and inter-subspace state derivatives can remain nonzero. Let $p_0$ set the momentum scale and measure energy in units of the hopping amplitude. Consider the two-orbital tight-binding Bloch Hamiltonian
\begin{equation}\label{eq:H1}
 H_1(p)=\sin(p/p_0)\,\sigma_x+[m+\cos(p/p_0)]\sigma_z,\qquad m>1,
\end{equation}
with upper-band energy $\eps_+(p)=R(p)=\{\sin^2(p/p_0)+[m+\cos(p/p_0)]^2\}^{1/2}$. We choose the formally symmetric orbital-coherence-weighted position observable
\begin{equation}\label{eq:O1}
 \hat O_1=\tfrac12\{r,\sigma_y\}=i\hbar\sigma_y\partial_p,
 \qquad r=i\hbar\partial_p.
\end{equation}
Both orbitals share a fixed microscopic embedding, and $\hbar/p_0$ sets the position scale. The factor $\sigma_y$ weights position by orbital coherence, providing a non-current test of the first-order comparison identity.

A real positive-energy spinor can be written $u_+=(\cos(\theta/2),\sin(\theta/2))^T$, where $\theta(p)=\arg[m+\cos(p/p_0)+i\sin(p/p_0)]$ and
\begin{equation}\label{eq:theta}
 \theta'(p)=\frac{1+m\cos(p/p_0)}{p_0R(p)^2}.
\end{equation}
The intraband matrix element $u_+^\dagger\sigma_yu_+$ vanishes, so $P\mathsf B_\eps P=\eps'(p)P\sigma_yP=0$. Nevertheless, $u_+^\dagger\sigma_y\partial_pu_+=-i\theta'/2$, giving
\begin{equation}\label{eq:1dcompare}
 P\hat O_1P=\frac{\hbar\theta'}{2}P,
 \qquad P\hat O_{1,\mathrm{tan}}P=0,
 \qquad \delta\mathfrak O_1=-\frac{\hbar\theta'}{2}.
\end{equation}
These are identities on smooth upper-band sections. Since $\hat O_1$ has no zeroth-order part and a regular one-dimensional energy fiber has no continuous tangent momentum coordinate, the tangential-first expression vanishes. At $p=\pi p_0/2$, one has $\eps'(p)=-m/[p_0\sqrt{m^2+1}]\neq0$ and $\delta\mathfrak O_1=-\hbar/[2p_0(m^2+1)]$, which equals $-\hbar/(10p_0)$ for $m=2$. The quantum metric $g_{pp}=\theta'^2/4$ saturates the state-resolved metric--vertex bound of Eq.~\eqref{eq:bound_general}:
\begin{equation}\label{eq:1dbound}
 |\delta\mathfrak O_1|^2=\hbar^2g_{pp}
 =\hbar^2\mathcal V_Eg_{EE},\quad \mathcal V_E=|\eps'|^2,
 \quad g_{EE}=g_{pp}/|\eps'|^2.
\end{equation}
The one-dimensional result shows that the Hermitian comparison is not restricted to Berry-curvature effects: inter-subspace coherence and the observable vertex already suffice.

\section{Orbital-current moments in multiband systems}\label{sec:moment}
We now apply the general framework to antisymmetric first moments of common-charge velocity currents. In a momentum-independent microscopic basis, $r_i=i\hbar\partial_{p_i}$ and $V_i=\partial_{p_i}H$, with the same scalar charge $q$ assigned to every microscopic component. This identifies the current vertex as $qV_i$. Momentum-dependent orbital embeddings or non-scalar charge assignments require modifications to this microscopic operator convention. The symmetrized antisymmetric first moment is
\begin{equation}\label{eq:M}
 \hat M_z=\frac q4\bigl(\{r_x,V_y\}-\{r_y,V_x\}\bigr).
\end{equation}
In the first-order form of Eq.~\eqref{eq:O}, the coefficients are
\begin{equation}\label{eq:Bx}
 B_x=\frac q2 V_y,\qquad B_y=-\frac q2 V_x,\qquad
 B_E=\frac q2(v_xV_y-v_yV_x)
\end{equation}
in a spectral chart that eliminates $p_z$. Differentiating $HP=\eps P$ and compressing to $\Ran P$ gives the Hellmann--Feynman identity, valid also for an exactly degenerate target subspace:
\begin{equation}\label{eq:HF}
 P(\partial_{p_i}H)P=v_iP.
\end{equation}
Therefore,
\begin{equation}\label{eq:momentzero}
 PB_EP=\frac q2(v_xv_y-v_yv_x)P=0,\qquad
 [P\hat M_zP,\eps]=0.
\end{equation}
The commutator equality holds on the common smooth band domain, where the compressed Hamiltonian acts as multiplication by $\eps$. Thus the complete compressed current moment is already fiberwise, without imposing a tangential-first prescription. This conclusion is independent of the number of complementary bands or their dispersions and does not rely on the Dirac algebra.

\subsection{Antisymmetric current moments in arbitrary dimension}
The cancellation in Eq.~\eqref{eq:momentzero} has a coordinate-independent extension. For any pair of coordinate indices $i,j$, define
\begin{equation}\label{eq:Mij}
 \hat M_{ij}=\frac{q}{4}\bigl(\{r_i,V_j\}-\{r_j,V_i\}\bigr),
 \qquad B_l^{(ij)}=\frac q2(\delta_{li}V_j-\delta_{lj}V_i).
\end{equation}
For any isolated scalar-dispersion eigenspace, whether nondegenerate or exactly degenerate, the projected principal coefficients satisfy
\begin{equation}\label{eq:hamvector}
 P B_l^{(ij)}P=\frac q2(\delta_{li}v_j-\delta_{lj}v_i)P,
 \qquad \sum_l v_l PB_l^{(ij)}P=0.
\end{equation}
Up to its scalar prefactor, the corresponding principal vector field in the $(p_i,p_j)$ plane is $v_j\partial_{p_i}-v_i\partial_{p_j}$. It is tangent to each regular energy level and divergence-free in these two momentum coordinates; it is the Hamiltonian vector field of $\eps$ up to the Poisson-bracket sign convention. Zeroth-order connection and geometric terms contribute to the fiber operator but do not affect this principal-symbol tangency. This argument extends to any real antisymmetric coefficient field $A_{ij}(\pp)$ with principal coefficients $B_i=\sum_j A_{ij}(\pp)V_j$: antisymmetry gives $P\mathsf B_\eps P=\sum_{ij}A_{ij}v_iv_jP=0$. The conclusion concerns the projected first-order symbol. If $A_{ij}$ depends on momentum, its derivatives still enter the lower-order Hermitian completion. Thus energy tangency follows from the common-charge velocity vertex, the Hellmann--Feynman identity, and antisymmetry, rather than from a model-specific Hamiltonian identity.

\subsection{Gap-weighted inter-subspace geometry}
Let $U(\pp)$ be a smooth local orthonormal frame of the selected subspace, so that $U^\dagger U=\one_r$ and $P=UU^\dagger$. Differentiating $HU=\eps U$ and projecting onto the complement yields
\begin{equation}\label{eq:interband}
 QV_iU=(\eps-H_Q)Q\partial_i U,\qquad H_Q=QHQ|_{\Ran Q}.
\end{equation}
Define the matrix-valued energy-gap-weighted tensor
\begin{equation}\label{eq:Xi}
 \Xi_{ij}=(Q\partial_iU)^\dagger(\eps-H_Q)(Q\partial_jU),\qquad
 \Xi_{ji}=\Xi_{ij}^\dagger
\end{equation}
and its antisymmetric Hermitian component
\begin{equation}\label{eq:Fgap}
 \mathcal F^{\rm gap}_{ij}=i(\Xi_{ij}-\Xi_{ji}).
\end{equation}
When the complementary bands have unequal energy gaps, $\mathcal F^{\rm gap}_{ij}$ cannot generally be written as a single gap multiplying the ordinary Berry curvature. The tensor $\Xi_{ij}$ retains the corresponding band-dependent gap weights.

By Eqs.~\eqref{eq:CN}, \eqref{eq:Bx}, and \eqref{eq:interband},
\begin{equation}\label{eq:Cexplicit}
 U^\dagger C_EU=\frac q{2v_z}(v_x\Xi_{yz}-v_y\Xi_{xz}).
\end{equation}
The Hermitian comparison identity therefore becomes
\begin{equation}\label{eq:master}
 \delta\mathfrak M_z
 =-\frac{q\hbar}{4v_z}\left(v_x\mathcal F^{\rm gap}_{yz}-v_y\mathcal F^{\rm gap}_{xz}\right).
\end{equation}
In the charge convention of Eq.~\eqref{eq:M}, define the orbital-moment matrix by
\begin{equation}\label{eq:mdefinition}
 \mathfrak m_i=-\frac{q\hbar}{2}\mathcal F^{\rm gap}_{jk},\qquad (i,j,k)\text{ cyclic}.
\end{equation}
For a single isolated band, this is the familiar gap-weighted orbital moment of wave-packet theory \cite{ChangNiu2008,XiaoRMP}. Equation~\eqref{eq:M} fixes the charge and sign conventions; alternative conventions for charge or magnetic coupling must be implemented consistently. The spectral comparison selects velocity-weighted components of this orbital-moment matrix. Related time-dependent quantum-geometric formulations connect energy-weighted interband quantities with optical mass, orbital angular momentum, and response sum rules \cite{VermaQueirozPNAS2025}. Substitution yields the local identity
\begin{equation}\label{eq:momentidentity}
 \delta\mathfrak M_z=\frac{v_x\mathfrak m_x+v_y\mathfrak m_y}{2v_z}.
\end{equation}
For an exactly degenerate rank-$r$ target subspace, Eq.~\eqref{eq:momentidentity} is an identity of Hermitian $r\times r$ matrices. Under a change of local frame $U\mapsto UG$, with $G(\pp)\in U(r)$, the projector remains unchanged and
\begin{equation}\label{eq:gapgauge}
 (Q\partial_iU)^\dagger(\eps-H_Q)(Q\partial_jU)
 \mapsto G^\dagger\Xi_{ij}G.
\end{equation}
Therefore $\mathcal F_{ij}^{\rm gap}$, $\mathfrak m_i$, and $\delta\mathfrak M_z$ transform by conjugation, as band-space operators must. Internal-frame covariance is independent of the transverse-lift condition of Sec.~\ref{sec:lift}: changing the lift can redistribute the normal and tangential contributions without changing the complete physical compression.

Equation~\eqref{eq:momentidentity} therefore relates a specified operator-prescription difference to transverse components of the conventional orbital moment. We next formulate this comparison for arbitrary lifts and then derive the complete physical fiber operator.

\subsection{The current-moment comparison as a vector}\label{sec:vector}
In three dimensions, fix a single transverse lift
$\mathcal N=\sum_l n_l\partial_{p_l}$, normalized by
$\mathbf v\cdot\mathbf n=1$, and use it for all three current-moment components. The entries of $\mathbf n$ and $\mathbf v$ are real scalars, whereas the components of $\boldsymbol{\mathfrak m}$ may be matrices.
With $\hat M_i=(q/4)\epsilon_{ijk}\{r_j,V_k\}$ (summation over repeated Cartesian indices), the comparison has the following vector form.
\begin{proposition}[Current-moment comparison for a specified lift]\label{prop:vectorlift}
The comparison vector is
\begin{equation}\label{eq:vectorlift}
 \delta\boldsymbol{\mathfrak M}_{\mathcal N}
 =\frac12\left[\mathbf n
 (\mathbf v\cdot\boldsymbol{\mathfrak m})
 -\boldsymbol{\mathfrak m}\right].
\end{equation}
\end{proposition}
\begin{proof}
For $q\ne0$, the inter-subspace vertex and the expression of the gap-weighted curvature in terms of the orbital moment read
\begin{equation}\label{eq:vectorvertex}
 (\Gamma_{\mathcal N})_i
 =\frac q2\epsilon_{ijk}v_jn_l\Xi_{kl},\qquad
 \mathcal F_{kl}^{\rm gap}
 =-\frac{2}{q\hbar}\epsilon_{klm}\mathfrak m_m.
\end{equation}
The anti-Hermitian part of this vertex yields
\begin{align}
 (\delta\mathfrak M_{\mathcal N})_i
 &=-\frac{q\hbar}{4}\epsilon_{ijk}v_jn_l
 \mathcal F_{kl}^{\rm gap}\nonumber\\
 &=\frac12\epsilon_{ijk}\epsilon_{klm}
 v_jn_l\mathfrak m_m\nonumber\\
 &=\frac12(\delta_{il}\delta_{jm}-\delta_{im}\delta_{jl})
 v_jn_l\mathfrak m_m\nonumber\\
 &=\frac12\bigl[n_i(\mathbf v\cdot\boldsymbol{\mathfrak m})
 -(\mathbf v\cdot\mathbf n)\mathfrak m_i\bigr].
 \label{eq:vectorcontract}
\end{align}
Here we used $\epsilon_{ijk}\epsilon_{klm}=\delta_{il}\delta_{jm}-\delta_{im}\delta_{jl}$. Together with $\mathbf v\cdot\mathbf n=1$, this proves Eq.~\eqref{eq:vectorlift}. Because $v_j$ and $n_l$ are scalar coefficients, the contraction also holds for matrix-valued orbital moments in a degenerate target subspace. If $q=0$, the current moment and comparison both vanish; the inverse relation in Eq.~\eqref{eq:vectorvertex} is then unnecessary.
\end{proof}
For $\mathbf n=\mathbf e_z/v_z$, its $z$ component is precisely
Eq.~\eqref{eq:momentidentity}.
For two lifts this gives
\begin{equation}\label{eq:vectorliftchange}
 \delta\boldsymbol{\mathfrak M}_{\mathcal N'}
 -\delta\boldsymbol{\mathfrak M}_{\mathcal N}
 =\frac12(\mathbf n'-\mathbf n)
 (\mathbf v\cdot\boldsymbol{\mathfrak m}).
\end{equation}
On a regular patch $\mathbf v\ne0$, and the difference $\mathbf n'-\mathbf n$ can be any tangent vector. Consequently, the full comparison vector is independent of all admissible transverse lifts if and only if
\begin{equation}\label{eq:currentliftinvariance}
 \mathbf v\cdot\boldsymbol{\mathfrak m}=0
\end{equation}
as a band-space matrix identity. This is the common-charge-current specialization of Proposition~\ref{prop:liftchange}. If a Euclidean metric on momentum space is chosen, the gradient lift $\mathbf n=\mathbf v/|\mathbf v|^2$ gives minus one half of the component of $\boldsymbol{\mathfrak m}$ perpendicular to $\mathbf v$. This gradient lift offers a particularly transparent geometric form of the comparison.

\subsection{Explicit physical current-moment fiber expression}\label{sec:physicalfiber}
In a chart eliminating $p_z$, introduce the energy-surface covariant derivatives $\nabla_a^{(E)}=D_a+U^\dagger D_aU$ for $a=x,y$. With the flat fiber measure obtained from the coarea half-density, the complete compression of the original physical current moment is as follows.
\begin{proposition}[Physical orbital-current fiber]\label{prop:physicalfiber}
The fiber expression of the original current moment is
\begin{equation}\label{eq:explicitphysicalfiber}
 \mathfrak M_z^{\rm phys}(E)
 =\frac{iq\hbar}{2}\left[
 v_y\nabla_x^{(E)}-v_x\nabla_y^{(E)}
 +\frac12(D_xv_y-D_yv_x)\right]+\mathfrak m_z.
\end{equation}
\end{proposition}
\begin{proof}
Because $V_i=\partial_{p_i}H$, equality of the mixed derivatives $\partial_{p_x}V_y=\partial_{p_y}V_x$ simplifies the symmetrically ordered microscopic current moment to
\begin{equation}\label{eq:physambient}
 \hat M_z=\frac{iq\hbar}{2}
 \bigl(V_y\partial_{p_x}-V_x\partial_{p_y}\bigr).
\end{equation}
Apply this operator to an ambient band wavefunction $\Psi=|v_z|^{1/2}U(E,x,y)\eta(E,x,y)$, then return to the flat-measure coarea representation. Differentiating $HU=\eps U$ gives
\begin{equation}\label{eq:physvertexsplit}
 U^\dagger V_i(\partial_{p_j}U)
 =v_iU^\dagger(\partial_{p_j}U)+\Xi_{ij}.
\end{equation}
The normal derivative of the band envelope $\eta$ and the corresponding intraband frame-derivative terms have the common coefficient $v_yv_x-v_xv_y=0$ and therefore cancel. Equation~\eqref{eq:physvertexsplit} then leaves tangential covariant transport together with the inter-subspace term
\begin{equation}\label{eq:physinterband}
 \frac{iq\hbar}{2}(\Xi_{yx}-\Xi_{xy})=\mathfrak m_z.
\end{equation}
Differentiating the scalar half-density adds $\tfrac12(v_yD_x-v_xD_y)\ln|v_z|$ inside the brackets of Eq.~\eqref{eq:explicitphysicalfiber}. This equals the tangential divergence term there, since
\begin{align}
 D_xv_y-D_yv_x
 &=-\frac{v_x}{v_z}\partial_{p_z}v_y
  +\frac{v_y}{v_z}\partial_{p_z}v_x\nonumber\\
 &=\frac{v_y\partial_{p_x}v_z-v_x\partial_{p_y}v_z}{v_z}
 =(v_yD_x-v_xD_y)\ln|v_z|,
 \label{eq:dividentity}
\end{align}
Here mixed partial derivatives of the scalar dispersion commute, $\partial_{p_i}v_j=\partial_{p_j}v_i$, and the chart is regular with $v_z\ne0$. Combining the tangential transport, the half-density contribution required for formal symmetry, and Eq.~\eqref{eq:physinterband} proves Eq.~\eqref{eq:explicitphysicalfiber}.
\end{proof}
The physical fiber operator therefore combines tangential covariant transport, the divergence term required for formal symmetry, and the intrinsic orbital moment $\mathfrak m_z$. The tangential-first construction differs from this complete expression by the comparison matrix associated with the chosen lift.

\subsection{Relation to the Dirac doublet}
An equal-gap specialization is provided by the free Dirac doublet considered in Ref.~\cite{GuoXuGuDirac}. For the free Hamiltonian $H_D=c\boldsymbol\alpha\cdot\pp+\beta mc^2$, the positive-energy eigenspace is a doublet with $\eps=E_{\pp}$; the complementary negative-energy doublet has energy $-E_{\pp}$. Hence $\eps-H_Q=2E_{\pp}$ on the complement, giving
\begin{equation}\label{eq:dirac}
 \mathcal F^{\rm gap}_{ij}=2E_{\pp}\,\mathcal F_{ij},\quad
 \delta\mathfrak M_z=-\frac{q\hbar E_{\pp}}{2p_z}
 (p_x\mathcal F_{yz}-p_y\mathcal F_{xz}),
\end{equation}
Here $v_i=c^2p_i/E_{\pp}$ and $\mathcal F_{ij}$ is the non-Abelian Berry curvature of the positive-energy projector, with the same sign convention as above. The common complementary gap makes the weighted curvature proportional to the ordinary non-Abelian curvature. The relativistic electron-vortex problem discussed by Bliokh, Dennis, and Nori \cite{BliokhDennisNori2011} provides the physical context; the spin--orbit and coherence-resolved consequences of this specialization are developed in Ref.~\cite{GuoXuGuDirac}. For general multiband systems, the same operator framework retains the full gap-weighted tensor of Eq.~\eqref{eq:Xi}.

\section{Microscopic realization and multiband checks}\label{sec:example}
We first construct a finite-range crystalline example and identify its microscopic current vertex. We then test the matrix-valued identities in a separate five-band model with an exactly degenerate target subspace.

\subsection{Finite-range three-dimensional Wannier model}\label{sec:wannier}
To illustrate a nonzero comparison without Dirac-specific structure, consider a two-orbital tight-binding Hamiltonian on a simple cubic lattice, with both orbitals at the same intracell position. We set the lattice constant $a=1$ and $\hbar=1$, so that the Bloch wavevector $\kk$ serves as the momentum coordinate in the dimensionless expressions below:
\begin{equation}\label{eq:H3}
 H_3(\kk)=\sin k_x\,\sigma_x+\sin k_y\,\sigma_y+(m+\cos k_z)\sigma_z,\qquad m>1.
\end{equation}
The model contains only on-site and nearest-neighbor hoppings. For $m>1$ the upper band remains isolated throughout the Brillouin torus and has the dispersion
\begin{equation}
 \eps_+=R,\qquad R^2=\sin^2 k_x+\sin^2 k_y+(m+\cos k_z)^2.
\end{equation}
On a regular patch with $v_z\ne0$, its energy gradients are
\begin{equation}\label{eq:v3}
 v_x=\frac{\sin k_x\cos k_x}{R},\quad
 v_y=\frac{\sin k_y\cos k_y}{R},\quad
 v_z=-\frac{(m+\cos k_z)\sin k_z}{R}.
\end{equation}
The momentum-dependent pseudospin texture has generically nonzero Berry curvature. Using the gap-weighted tensor convention of Eqs.~\eqref{eq:Xi}--\eqref{eq:Fgap}, we obtain
\begin{equation}\label{eq:exampledelta}
 \frac{\delta\mathfrak M_z}{q}
 =\frac{(\sin^2k_x+\sin^2k_y)\cos k_x\cos k_y}
 {4(m+\cos k_z)[\sin^2k_x+\sin^2k_y+(m+\cos k_z)^2]}.
\end{equation}
The comparison is generically nonzero in this ordinary finite-range lattice model. Equation~\eqref{eq:exampledelta} therefore gives an explicit momentum-dependent realization of the general operator-prescription difference, with no reliance on relativistic spinor structure.

For an independent numerical check of this lattice example, choose $m=2$ and $\kk_0=(0.5,0.7,1.0)$. Equation~\eqref{eq:exampledelta} gives
\begin{equation}\label{eq:number}
 \delta\mathfrak M_z(\kk_0)/q=0.0060013279055419.
\end{equation}
We independently construct $P_+(\kk)$ from the upper-band eigenvector, approximate $\partial_{k_z}P$ by centered differences, and evaluate $-i(C_E-C_E^\dagger)/2$ with the unprojected microscopic velocity matrices. For step sizes from $10^{-4}$ to $10^{-6}$, the difference from Eq.~\eqref{eq:number} remains below $10^{-10}$. The error decreases with the expected second-order trend before floating-point cancellation becomes relevant. This check does not use an independently fitted Berry-curvature expression. Section~\ref{sec:multibandcheck} tests the matrix identities in a degenerate five-band setting with unequal complementary gaps.

\subsection{Physical current vertex and Ward identity}\label{sec:ward}
To connect the velocity matrices in Eq.~\eqref{eq:M} to a microscopic charge current, consider a finite-range translationally invariant tight-binding Hamiltonian in a fixed orbital embedding. For orbitals sharing one intracell position it can be written as
\begin{equation}
 H(\kk)=\sum_{\bm\delta}t_{\bm\delta}\,e^{i\kk\cdot\bm\delta},\qquad
 t_{-\bm\delta}=t_{\bm\delta}^\dagger.
\end{equation}
For straight hopping bonds, the Peierls current vertex at finite wavevector transfer $\mathbf Q$, with its overall charge and $\hbar$ factors removed, is
\begin{equation}\label{eq:wardcurrent}
 J_i(\kk,\mathbf Q)=i\sum_{\bm\delta}\delta_i\,t_{\bm\delta}
 e^{i\kk\cdot\bm\delta}\,\mathrm{sinc}(\mathbf Q\cdot\bm\delta/2).
\end{equation}
Here $\mathrm{sinc}(x)=\sin x/x$, with its continuous value at $x=0$. If $\kk$ denotes a physical wavevector, the charge-current vertex is $(q/\hbar)J_i$; in the units of Sec.~\ref{sec:wannier} it reduces to $qJ_i$. The identity $2\sin x=2x\,\mathrm{sinc}(x)$ then gives the lattice Ward identity
\begin{equation}\label{eq:ward}
 \mathbf Q\cdot\mathbf J(\kk,\mathbf Q)
 =H(\kk+\mathbf Q/2)-H(\kk-\mathbf Q/2),\qquad
 J_i(\kk,\mathbf0)=\partial_{k_i}H(\kk).
\end{equation}
If orbitals occupy different intracell positions, the displacement $\bm\delta$ in each hopping matrix element must include the corresponding embedding offsets \cite{VanderbiltBook}. Related issues of microscopic current and spatially dispersive multipole response are treated in translationally covariant formulations \cite{PozoSouza2023}. A momentum-dependent change of basis must also transform the position embedding and electromagnetic coupling path. Equation~\eqref{eq:ward} encodes the longitudinal continuity constraint, but by itself does not determine a unique transverse finite-$\mathbf Q$ vertex for arbitrary current paths. The co-located orbitals and straight nearest-neighbor bonds of Eq.~\eqref{eq:H3} avoid this ambiguity.

\subsection{Five-band checks with a rank-two eigenspace}\label{sec:multibandcheck}
To check the matrix relations when the complementary energy gaps are unequal and momentum dependent, consider
\begin{align}
 H(\pp)&=\mathcal V(\pp)\Lambda(\pp)\mathcal V(\pp)^\dagger,\\
 \mathcal V(\pp)&=e^{-ip_xA_x}e^{-ip_yA_y}e^{-ip_zA_z},\nonumber\\
 \Lambda&=\operatorname{diag}(\eps,\eps,\eps+g_1,\eps+g_2,\eps+g_3).
\end{align}
The $A_i$ are fixed Hermitian matrices. The first two columns of $\mathcal V$ form the local orthonormal frame $U$ of an exactly degenerate rank-two eigenspace. In dimensionless units we take
\begin{align}
 \eps&=0.2p_x^2+0.15p_y^2+s(p_z+0.1p_z^2),\qquad s=\pm1,\\
 (g_1,g_2,g_3)&=(1.3+0.05\sin p_x,\,2.2+0.08\cos p_y,\,
 3.1+0.03\sin p_z).\nonumber
\end{align}
The target eigenspace is isolated because all three complementary gaps remain positive, and those gaps vary independently. We test 16 points near $(0.5,-0.35,0.8)$, with eight points for each sign of $v_z$, using Hermitian matrices generated with the fixed random seed $20261027$. The accompanying reproducibility script specifies the matrices and sampling procedure. For general smooth Hermitian $B_i$, the replacement
\begin{equation}
 B_z\longmapsto B_z-\frac{1}{v_z}P\Bigl(\sum_i v_iB_i\Bigr)P
\end{equation}
enforces $P\mathsf B_\eps P=0$ on the regular neighborhood while leaving the inter-subspace vertex unconstrained.

For these 16 fixed-seed samples, the maximum Frobenius-norm residuals of the gap-weighted moment identity, vector-lift relation, complete matrix-valued physical fiber expression, and projected normal-symbol condition are below $1.3\times10^{-16}$, $8\times10^{-16}$, $1.1\times10^{-15}$, and $1.5\times10^{-15}$, respectively. A centered-difference check of $\partial_{p_i}H$ with step $2\times10^{-5}$ gives a maximum residual below $2.1\times10^{-9}$. The chosen five-band dispersion has zero tangential divergence, so a separate smooth dispersion with mixed momentum dependence is used to verify the nonzero Coarea half-density contribution; the discrepancy is below $9\times10^{-14}$. A finite-$\mathbf Q$ Peierls vertex also satisfies Eq.~\eqref{eq:ward} within $2\times10^{-16}$. Together, these independent tests cover the interband matrix structure, the coarea half-density, and the microscopic current vertex used in the analytic theory.

\section{Symmetry and measurement interpretation}\label{sec:physical}
\subsection{Symmetry restrictions}
The comparison identity in Eq.~\eqref{eq:momentidentity} provides a symmetry test, with an important qualification: the transverse lift must transform consistently with the symmetry. Group velocity transforms as a polar vector and orbital moment as an axial vector; the comparison vector consequently has axial-vector transformation properties when the lift is mirror covariant. Consider a Hamiltonian with reflection symmetry $k_x\mapsto-k_x$. For a nondegenerate band, choosing mirror-related lifts and identifying the corresponding band states gives
\begin{equation}\label{eq:mirror}
 \delta\mathfrak M_z(-k_x,k_y,k_z)=-\delta\mathfrak M_z(k_x,k_y,k_z)
\end{equation}
for the corresponding mirror-related states. In a degenerate subspace, the matrix relation additionally involves conjugation by the mirror sewing matrix. At mirror-invariant momenta, the expectation of this mirror-odd component vanishes in a mirror-invariant state; its momentum average likewise vanishes for a mirror-symmetric preparation. Such a cancellation requires the prescribed lift to respect the symmetry. A direction-selective preparation can remove the cancellation, but the resulting contrast is not itself protected by the mirror symmetry.

The Wannier model in Sec.~\ref{sec:wannier} is not assumed to possess this $x$-mirror symmetry: an even band dispersion alone does not establish a mirror action on the microscopic orbitals. A separate, structural example is
\begin{equation}\label{eq:Htilt}
 H_w(\kk)=w\sin k_x\,\one+
 \sin k_y\,\sigma_x+\sin k_z\,\sigma_y+(m+t\cos k_z)\sigma_z.
\end{equation}
Let $w,t$ be real and $m>|t|$, and work in a regular local region with $v_z\ne0$, using the lattice units of Sec.~\ref{sec:wannier}. The target bands remain isolated. Because the eigenspace projector is independent of $k_x$, $\mathcal F_{xy}=0$ and the conventional intrinsic component $\mathfrak m_z$ vanishes. Nevertheless, $\mathfrak m_x$ is generically nonzero, while $v_x=w\cos k_x$; the comparison in Eq.~\eqref{eq:momentidentity} can therefore remain finite. Varying $w$ changes the energy-shell geometry without changing the projector or the intrinsic $\mathfrak m_z$. This example isolates how the chosen spectral restriction probes orbital-moment components beyond the longitudinal intrinsic component $\mathfrak m_z$.

\subsection{Physical observability and measurement protocols}
Periodic driving and step-response protocols have been proposed to probe quantum geometry, while circular-dichroism measurements provide an experimental probe of related geometric and topological properties \cite{OzawaGoldman2018,Asteria2019,VermaQueiroz2025}. These approaches concern specified response functionals. They do not, by themselves, measure the local difference between the two operator prescriptions defined in Eq.~\eqref{eq:delta}.

For example, one may compare a volume-integrated position-weighted current in a prepared state $\Psi_A$ with an energy-filtered current moment measured across a plane for another preparation $\Psi_B$. These are distinct preparation--detection functionals, with potentially different momentum weights, normalization conventions, and detector geometries. Their measured difference cannot in general be identified with the local matrix $\delta O$ of Eq.~\eqref{eq:delta}. Conversely, a fixed microscopic observable evaluated for the same state and detector has a unique expectation value: the comparison term must not be added to that result as a separate response.

Relating the operator comparison to an experiment thus requires explicit preparation and detection prescriptions, normalization matching, and a benchmark against the appropriate microscopic current calculation, for example using a Peierls vertex or a Kubo response where applicable. Recent work on the orbital magnetoelectric effect distinguishes an intraband Edelstein contribution, associated with equilibrium orbital angular momentum and Fermi-surface displacement, from an interband quantum-geometric contribution involving field-induced interband coherence. The latter includes an electric-field-induced band-diagonal charge dipole governed by the quantum metric \cite{CullenEtAl2026}. The Dirac packet--beam comparison in Ref.~\cite{GuoXuGuDirac} involves distinct preparation and normalization procedures, illustrating why any connection between the local operator identity and a measured contrast must remain protocol specific.

\subsection{Narrow-energy packet limit}\label{sec:narrow}
The local fiber comparison can be related to normalized ambient wave packets without treating an individual energy shell as a positive-measure subspace of the ambient $L^2$ space. Work in a regular product chart $I\times K$, where $K$ is a compact transverse momentum region, $E_0$ lies in the interior of $I$, and $|v_n|$ is bounded away from zero. Choose a smooth local band frame $U(E,x)$ and $\eta\in C_c^\infty(K;\mathbb C^r)$ with unit norm and support in the interior of $K$. Let $h\in C_c^\infty(\mathbb R)$ satisfy $\int|h|^2=1$ and define $h_\sigma(t)=\sigma^{-1/2}h(t/\sigma)$. For sufficiently small $\sigma$, the energy support lies within $I$. The normalized ambient band packet
\begin{equation}\label{eq:packetlimit}
 \Psi_\sigma(\pp)=|v_n(\pp)|^{1/2}h_\sigma(\eps(\pp)-E_0)U(\pp)\eta(x)
\end{equation}
is carried by the unitary half-density map to $h_\sigma(E-E_0)U(E,x)\eta(x)$. If the complete compression $P\widetilde OP$ acts fiberwise and its fiber quadratic form $\mathcal A_E[\eta]$ is continuous at $E_0$ on the fixed compact transverse support, then
\begin{equation}\label{eq:packetlimit2}
 \lim_{\sigma\to0}\langle\Psi_\sigma,P\hat OP\Psi_\sigma\rangle
 =\lim_{\sigma\to0}\int\dd E\,|h_\sigma(E-E_0)|^2\mathcal A_E[\eta]
 =\mathcal A_{E_0}[\eta].
\end{equation}
The same approximate-identity argument applies to the tangential-first fiber quadratic form, provided its coefficients are continuous on the same support. For matched spectral amplitudes and a fixed transverse lift, the tangential-first limit minus the complete-operator limit equals $\langle\eta,\delta O(E_0)\eta\rangle$. The result supplies a controlled narrow-energy realization of the fiber comparison, under the stated regularity and continuity assumptions.

\section{Discussion and conclusions}\label{sec:conclusion}
Fixing the energy of a multicomponent quantum state is more than selecting an energy surface: for differential observables it raises the further question of whether the original physical operator acts within that surface's Hilbert-space fiber. We resolve this question for Hermitian first-order observables through a necessary and sufficient local principal-symbol criterion. The coarea half-density supplies the corresponding formally symmetric representation, and commutation with smooth energy filters gives the criterion a direct spectral meaning.

Even when the physical compression is fiberwise, performing tangential reduction before projection can yield a different operator. The Hermitian comparison is selected jointly by the observable vertex and inter-subspace quantum geometry, with a state-resolved metric bound. Our transverse-lift transformation law identifies exactly how that comparison changes when neighboring energy surfaces are identified differently. The coordinate-shear example makes the distinction explicit: the complete physical compression is unchanged while the alternative construction varies with the lift.

For antisymmetric moments of common-charge velocity currents, energy-fiber compatibility follows directly from the Hellmann--Feynman identity and antisymmetry, for isolated eigenspaces of any rank and with unequal complementary gaps. Their complete physical fiber operators retain covariant tangential transport and the conventional intrinsic orbital moment, while the comparison vector is governed by gap-weighted orbital-moment matrices. The orbital-coherence, finite-range Wannier, and rank-two five-band examples exhibit these results across distinct multicomponent settings.

The analysis concerns regular local energy charts and smooth isolated scalar-dispersion eigenspaces; global self-adjoint realizations and singular spectral regions require separate treatment. Connecting an operator comparison to experiment likewise calls for specified preparation and detection protocols, as discussed in Sec.~\ref{sec:physical}. Within this setting, spectral restriction acquires a precise operator-level meaning: the theory determines when an energy-resolved description retains the complete physical observable and separates this intrinsic structure from the geometry of alternative reduction prescriptions. This provides a systematic basis for interpreting position-weighted observables at fixed energy.

\section*{Supplementary material}
See the supplementary material for the fixed-seed numerical verification procedures, the reproducible Python source code, and the instructions used to check the Wannier, five-band, Peierls Ward-identity, and Coarea-divergence results.

% JMP/AIP submission checks (confirm with ALL authors before upload):
% AIP requires a conflict-of-interest disclosure, even when none exist.
% If all authors confirm none, add: \section*{Conflict of Interest}
%                            The authors have no conflicts to disclose.
% AIP requires a CRediT-style Author Contributions statement; do not invent roles.
% Add verified funding/acknowledgments if appropriate.

\section*{Data availability statement}
No external data sets were used. The model Hamiltonians and analytic expressions are given in the article. A Python verification script supplied as supplementary material reproduces the reported fixed-seed five-band matrix checks, the Wannier-projector calculation, the finite-wavevector Peierls Ward-identity check, and a separate nonzero Coarea-divergence test. These numerical tests complement the analytic proofs.

% Funding/acknowledgments, COI and author contributions: require author confirmation (not invented).


\begin{thebibliography}{99}
\setlength{\itemsep}{0pt}
\setlength{\parsep}{0pt}
\raggedright
\small
\bibitem{Berry1984}M. V. Berry, Quantal phase factors accompanying adiabatic changes, \emph{Proc. R. Soc. Lond. A} \textbf{392}, 45--57 (1984). \href{https://doi.org/10.1098/rspa.1984.0023}{doi:10.1098/rspa.1984.0023}.
\bibitem{WilczekZee}F. Wilczek and A. Zee, Appearance of gauge structure in simple dynamical systems, \emph{Phys. Rev. Lett.} \textbf{52}, 2111--2114 (1984). \href{https://doi.org/10.1103/PhysRevLett.52.2111}{doi:10.1103/PhysRevLett.52.2111}.
\bibitem{ProvostVallee}J. P. Provost and G. Vall\'ee, Riemannian structure on manifolds of quantum states, \emph{Commun. Math. Phys.} \textbf{76}, 289--301 (1980). \href{https://doi.org/10.1007/BF02193559}{doi:10.1007/BF02193559}.
\bibitem{SundaramNiu}G. Sundaram and Q. Niu, Wave-packet dynamics in slowly perturbed crystals: Gradient corrections and Berry-phase effects, \emph{Phys. Rev. B} \textbf{59}, 14915--14925 (1999). \href{https://doi.org/10.1103/PhysRevB.59.14915}{doi:10.1103/PhysRevB.59.14915}.
\bibitem{XiaoRMP}D. Xiao, M.-C. Chang, and Q. Niu, Berry phase effects on electronic properties, \emph{Rev. Mod. Phys.} \textbf{82}, 1959--2007 (2010). \href{https://doi.org/10.1103/RevModPhys.82.1959}{doi:10.1103/RevModPhys.82.1959}.
\bibitem{CulcerYaoNiu}D. Culcer, Y. Yao, and Q. Niu, Coherent wave-packet evolution in coupled bands, \emph{Phys. Rev. B} \textbf{72}, 085110 (2005). \href{https://doi.org/10.1103/PhysRevB.72.085110}{doi:10.1103/PhysRevB.72.085110}.
\bibitem{LuttingerKohn1955} J. M. Luttinger and W. Kohn, Motion of electrons and holes in perturbed periodic fields, \emph{Phys. Rev.} \textbf{97}, 869--883 (1955). \href{https://doi.org/10.1103/PhysRev.97.869}{doi:10.1103/PhysRev.97.869}.
\bibitem{Blount1962} E. I. Blount, Formalisms of band theory, in \emph{Solid State Physics}, vol. \textbf{13}, edited by F. Seitz and D. Turnbull (Academic Press, 1962), pp.~305--373. \href{https://doi.org/10.1016/S0081-1947(08)60459-2}{doi:10.1016/S0081-1947(08)60459-2}.
\bibitem{TKNN1982} D. J. Thouless, M. Kohmoto, M. P. Nightingale, and M. den Nijs, Quantized Hall conductance in a two-dimensional periodic potential, \emph{Phys. Rev. Lett.} \textbf{49}, 405--408 (1982). \href{https://doi.org/10.1103/PhysRevLett.49.405}{doi:10.1103/PhysRevLett.49.405}.
\bibitem{Simon1983} B. Simon, Holonomy, the quantum adiabatic theorem, and Berry's phase, \emph{Phys. Rev. Lett.} \textbf{51}, 2167--2170 (1983). \href{https://doi.org/10.1103/PhysRevLett.51.2167}{doi:10.1103/PhysRevLett.51.2167}.
\bibitem{Zak1989} J. Zak, Berry's phase for energy bands in solids, \emph{Phys. Rev. Lett.} \textbf{62}, 2747--2750 (1989). \href{https://doi.org/10.1103/PhysRevLett.62.2747}{doi:10.1103/PhysRevLett.62.2747}.
\bibitem{AnandanAharonov1990} J. Anandan and Y. Aharonov, Geometry of quantum evolution, \emph{Phys. Rev. Lett.} \textbf{65}, 1697--1700 (1990). \href{https://doi.org/10.1103/PhysRevLett.65.1697}{doi:10.1103/PhysRevLett.65.1697}.
\bibitem{GuoXuGuDirac}Z. Guo, B. Xu, and Q. Gu, ``Spectral reduction selects the observable imprint of Dirac quantum geometry,'' arXiv:2610.38379 (2026). \href{https://arxiv.org/abs/2610.38379}{arXiv:2610.38379}.
\bibitem{Nenciu1991} G. Nenciu, Dynamics of band electrons in electric and magnetic fields: rigorous justification of the effective Hamiltonians, \emph{Rev. Mod. Phys.} \textbf{63}, 91--127 (1991). \href{https://doi.org/10.1103/RevModPhys.63.91}{doi:10.1103/RevModPhys.63.91}.
\bibitem{PanatiSpohnTeufel2003} G. Panati, H. Spohn, and S. Teufel, Effective dynamics for Bloch electrons: Peierls substitution and beyond, \emph{Commun. Math. Phys.} \textbf{242}, 547--578 (2003). \href{https://doi.org/10.1007/s00220-003-0950-1}{doi:10.1007/s00220-003-0950-1}.
\bibitem{PeottaTorma2015} S. Peotta and P. T\"orm\"a, Superfluidity in topologically nontrivial flat bands, \emph{Nat. Commun.} \textbf{6}, 8944 (2015). \href{https://doi.org/10.1038/ncomms9944}{doi:10.1038/ncomms9944}.
\bibitem{Kolodrubetz2017} M. Kolodrubetz, D. Sels, P. Mehta, and A. Polkovnikov, Geometry and non-adiabatic response in quantum and classical systems, \emph{Phys. Rep.} \textbf{697}, 1--87 (2017). \href{https://doi.org/10.1016/j.physrep.2017.07.001}{doi:10.1016/j.physrep.2017.07.001}.
\bibitem{LiuQiangLuXie2025} T. Liu, X.-B. Qiang, H.-Z. Lu, and X. C. Xie, Quantum geometry in condensed matter, \emph{Natl. Sci. Rev.} \textbf{12}, nwae334 (2025). \href{https://doi.org/10.1093/nsr/nwae334}{doi:10.1093/nsr/nwae334}.
\bibitem{YuReview2025} J. Yu, B. A. Bernevig, R. Queiroz, E. Rossi, P. T\"orm\"a, and B.-J. Yang, Quantum geometry in quantum materials, \emph{npj Quantum Mater.} \textbf{10}, 101 (2025). \href{https://doi.org/10.1038/s41535-025-00801-3}{doi:10.1038/s41535-025-00801-3}.
\bibitem{VermaMollHolderQueiroz2026} N. Verma, P. J. W. Moll, T. Holder, and R. Queiroz, Quantum geometry and the hidden scales in materials, \emph{Nat. Rev. Phys.} \textbf{8}, 226--239 (2026). \href{https://doi.org/10.1038/s42254-026-00923-y}{doi:10.1038/s42254-026-00923-y}.
\bibitem{Kato}T. Kato, \emph{Perturbation Theory for Linear Operators}, 2nd ed. (Springer, Berlin, 1995). \href{https://doi.org/10.1007/978-3-642-66282-9}{doi:10.1007/978-3-642-66282-9}.
\bibitem{ReedSimonIV}M. Reed and B. Simon, \emph{Methods of Modern Mathematical Physics IV: Analysis of Operators} (Academic Press, New York, 1978).
\bibitem{MitscherlingAvdoshkinMoore}J. Mitscherling, A. Avdoshkin, and J. E. Moore, Gauge-invariant projector calculus for quantum state geometry and applications to observables in crystals, \emph{Phys. Rev. B} \textbf{112}, 085104 (2025). \href{https://doi.org/10.1103/qscv-qxqt}{doi:10.1103/qscv-qxqt}.
\bibitem{XuHallerHegde}C. Xu, A. Haller, S. Hegde, T. Meng, and T. L. Schmidt, Quantum geometry in the dynamics of band-projected operators, arXiv:2503.11425 (2025). \href{https://arxiv.org/abs/2503.11425}{arXiv:2503.11425}.
\bibitem{AvdoshkinPopov2023} A. Avdoshkin and F. K. Popov, Extrinsic geometry of quantum states, \emph{Phys. Rev. B} \textbf{107}, 245136 (2023). \href{https://doi.org/10.1103/PhysRevB.107.245136}{doi:10.1103/PhysRevB.107.245136}.
\bibitem{AhnGuoNagaosa2022} J. Ahn, G.-Y. Guo, N. Nagaosa, and A. Vishwanath, Riemannian geometry of resonant optical responses, \emph{Nat. Phys.} \textbf{18}, 290--295 (2022). \href{https://doi.org/10.1038/s41567-021-01465-z}{doi:10.1038/s41567-021-01465-z}.
\bibitem{Thonhauser2005} T. Thonhauser, D. Ceresoli, D. Vanderbilt, and R. Resta, Orbital magnetization in periodic insulators, \emph{Phys. Rev. Lett.} \textbf{95}, 137205 (2005). \href{https://doi.org/10.1103/PhysRevLett.95.137205}{doi:10.1103/PhysRevLett.95.137205}.
\bibitem{Ceresoli2006} D. Ceresoli, T. Thonhauser, D. Vanderbilt, and R. Resta, Orbital magnetization in crystalline solids: Multi-band insulators, Chern insulators, and metals, \emph{Phys. Rev. B} \textbf{74}, 024408 (2006). \href{https://doi.org/10.1103/PhysRevB.74.024408}{doi:10.1103/PhysRevB.74.024408}.
\bibitem{ShiVignaleXiaoNiu2007} J. Shi, G. Vignale, D. Xiao, and Q. Niu, Quantum theory of orbital magnetization and its generalization to interacting systems, \emph{Phys. Rev. Lett.} \textbf{99}, 197202 (2007). \href{https://doi.org/10.1103/PhysRevLett.99.197202}{doi:10.1103/PhysRevLett.99.197202}.
\bibitem{SouzaVanderbilt2008} I. Souza and D. Vanderbilt, Dichroic $f$-sum rule and the orbital magnetization of crystals, \emph{Phys. Rev. B} \textbf{77}, 054438 (2008). \href{https://doi.org/10.1103/PhysRevB.77.054438}{doi:10.1103/PhysRevB.77.054438}.
\bibitem{ChangNiu2008}M.-C. Chang and Q. Niu, Berry curvature, orbital moment, and effective quantum theory of electrons in electromagnetic fields, \emph{J. Phys.: Condens. Matter} \textbf{20}, 193202 (2008). \href{https://doi.org/10.1088/0953-8984/20/19/193202}{doi:10.1088/0953-8984/20/19/193202}.
\bibitem{ZhongMooreSouza}S. Zhong, J. E. Moore, and I. Souza, Gyrotropic magnetic effect and the magnetic moment on the Fermi surface, \emph{Phys. Rev. Lett.} \textbf{116}, 077201 (2016). \href{https://doi.org/10.1103/PhysRevLett.116.077201}{doi:10.1103/PhysRevLett.116.077201}.
\bibitem{Wannier1937} G. H. Wannier, The structure of electronic excitation levels in insulating crystals, \emph{Phys. Rev.} \textbf{52}, 191--197 (1937). \href{https://doi.org/10.1103/PhysRev.52.191}{doi:10.1103/PhysRev.52.191}.
\bibitem{MarzariVanderbilt1997} N. Marzari and D. Vanderbilt, Maximally localized generalized Wannier functions for composite energy bands, \emph{Phys. Rev. B} \textbf{56}, 12847--12865 (1997). \href{https://doi.org/10.1103/PhysRevB.56.12847}{doi:10.1103/PhysRevB.56.12847}.
\bibitem{MarzariReview2012} N. Marzari, A. A. Mostofi, J. R. Yates, I. Souza, and D. Vanderbilt, Maximally localized Wannier functions: Theory and applications, \emph{Rev. Mod. Phys.} \textbf{84}, 1419--1475 (2012). \href{https://doi.org/10.1103/RevModPhys.84.1419}{doi:10.1103/RevModPhys.84.1419}.
\bibitem{GaoYangNiu}Y. Gao, S. A. Yang, and Q. Niu, Field induced positional shift of Bloch electrons and its dynamical implications, \emph{Phys. Rev. Lett.} \textbf{112}, 166601 (2014). \href{https://doi.org/10.1103/PhysRevLett.112.166601}{doi:10.1103/PhysRevLett.112.166601}.
\bibitem{ShindouImura2005} R. Shindou and K.-I. Imura, Noncommutative geometry and non-Abelian Berry phase in the wave-packet dynamics of Bloch electrons, \emph{Nucl. Phys. B} \textbf{720}, 399--435 (2005). \href{https://doi.org/10.1016/j.nuclphysb.2005.05.019}{doi:10.1016/j.nuclphysb.2005.05.019}.
\bibitem{ShinadaNagaosa2025} K. Shinada and N. Nagaosa, Quantum geometric bounds for observables: Linear responses, Drude weight, and orbital magnetization, \emph{Phys. Rev. B} \textbf{112}, 155158 (2025). \href{https://doi.org/10.1103/qxbl-qd4f}{doi:10.1103/qxbl-qd4f}.
\bibitem{VermaQueirozPNAS2025} N. Verma and R. Queiroz, Instantaneous response and quantum geometry of insulators, \emph{Proc. Natl. Acad. Sci. U.S.A.} \textbf{122}, e2405837122 (2025). \href{https://doi.org/10.1073/pnas.2405837122}{doi:10.1073/pnas.2405837122}.
\bibitem{BliokhDennisNori2011} K. Y. Bliokh, M. R. Dennis, and F. Nori, Relativistic electron vortex beams: Angular momentum and spin-orbit interaction, \emph{Phys. Rev. Lett.} \textbf{107}, 174802 (2011). \href{https://doi.org/10.1103/PhysRevLett.107.174802}{doi:10.1103/PhysRevLett.107.174802}.
\bibitem{VanderbiltBook}D. Vanderbilt, \emph{Berry Phases in Electronic Structure Theory} (Cambridge University Press, Cambridge, 2018). \href{https://doi.org/10.1017/9781316662205}{doi:10.1017/9781316662205}.
\bibitem{PozoSouza2023} \'{O}. Pozo and I. Souza, Multipole theory of optical spatial dispersion in crystals, \emph{SciPost Phys.} \textbf{14}, 118 (2023). \href{https://doi.org/10.21468/SciPostPhys.14.5.118}{doi:10.21468/SciPostPhys.14.5.118}.
\bibitem{OzawaGoldman2018} T. Ozawa and N. Goldman, Extracting the quantum metric tensor through periodic driving, \emph{Phys. Rev. B} \textbf{97}, 201117(R) (2018). \href{https://doi.org/10.1103/PhysRevB.97.201117}{doi:10.1103/PhysRevB.97.201117}.
\bibitem{Asteria2019} L. Asteria \emph{et al.}, Measuring quantized circular dichroism in ultracold topological matter, \emph{Nat. Phys.} \textbf{15}, 449--454 (2019). \href{https://doi.org/10.1038/s41567-019-0417-8}{doi:10.1038/s41567-019-0417-8}.
\bibitem{VermaQueiroz2025} N. Verma and R. Queiroz, Framework to measure quantum metric from step response, \emph{Phys. Rev. Lett.} \textbf{134}, 106403 (2025). \href{https://doi.org/10.1103/PhysRevLett.134.106403}{doi:10.1103/PhysRevLett.134.106403}.
\bibitem{CullenEtAl2026} J. H. Cullen, D. P. Arovas, R. Raimondi, and D. Culcer, Quantum geometry and quantum capacitance in the orbital magneto-electric effect, \emph{Adv. Phys.} (published online 21 October 2026). \href{https://doi.org/10.1080/00018732.2026.2750735}{doi:10.1080/00018732.2026.2750735}.
\end{thebibliography}
\end{document}